\documentclass{WileyMSP-template}
\usepackage{amsmath,amsfonts}
\usepackage{mathtools}
\usepackage{textcomp}

\usepackage{graphicx}
\usepackage{adjustbox}
\usepackage{xcolor}
\usepackage{soul}
\usepackage[normalem]{ulem}
\usepackage{tikz}
\usetikzlibrary{shapes.geometric, arrows}

\tikzset{
    startstop/.style={rectangle, rounded corners, minimum width=3cm, minimum height=1cm, text centered, draw=black, fill=red!30},
    process/.style={rectangle, minimum width=3cm, minimum height=1cm, text centered, draw=black, fill=blue!20},
    arrow/.style={thick,->,>=stealth}
}

\usepackage{array}
\usepackage{multirow}
\usepackage{tabularx,booktabs}
\usepackage{stfloats}
\usepackage[caption=false,font=normalsize,labelfont=sf,textfont=sf]{subfig}
\usepackage{setspace}
\usepackage{verbatim}

\usepackage{algorithm}
\usepackage{algorithmic}

\usepackage[switch]{lineno} 

\usepackage{xr-hyper}

\usepackage{url}

\usepackage[colorlinks=true, linkcolor=blue, citecolor=red, urlcolor=magenta]{hyperref}

\begin{document}

\pagestyle{fancy}
\rhead{\includegraphics[width=2.5cm]{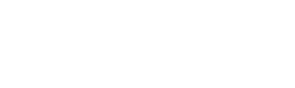}}

\title{High-Sensitivity Continuous-Wave Distributed Acoustic Sensing Enabled by an Ultra-Low Phase Noise Laser}

\maketitle


\author{Sumit Ghosh},
\author{Stanley Johnson},
\author{Shivaraj Kandhasamy}, and
\author{Subhadeep De*}



\begin{affiliations}
Inter-University Centre for Astronomy and Astrophysics (IUCAA),\\
Post bag 4, Ganeshkhind, Pune, 411007, Maharashtra, India.\\
Email Address: subhadeep@iucaa.in*

\end{affiliations}



\begin{abstract}

Accurate, distributed sensing of acoustic or seismic signals is crucial for life-saving disaster management, strategic applications, industrial monitoring, scientific exploration, and structural health diagnostics. Optical fiber–based sensing offers a unique combination of broadband sensing, long-range coverage, remote interrogation, and multiplexing across multiple sensing channels via a single interrogator. Its scalability translates into a cost-effective, robust, and highly deployable monitoring architecture. We demonstrate optical fiber-based distributed sensing using a continuous-wave (CW), nearly monochromatic probe laser (linewidth $\sim1$ Hz, low intrinsic phase noise) exhibiting ultra-low linear frequency drift ($\sim33$ mHz/s) to pick up the environmental perturbations resulting in additional phase noise while propagating through the fiber, thereby extracting the relevant information by implementing a ``dual" self-heterodyne detection scheme. An accurate laser frequency-shift measurement as low as 4 mHz achieves unprecedented sensing accuracy of $190 \, \rm{f}\epsilon$ and $\pm\,0.85\,\mathrm{m}$ position localization demonstrated over 80 km fiber across an exceptionally broad bandwidth spanning from sub-mHz to kHz with mHz sensing resolution. This approach uses forward-propagating CW photons, potentially enabling an extension of the sensing length. Additionally, the self-heterodyne makes the system intrinsically immune to drift, thereby opening a new frontier for maintenance-free operation.

\end{abstract}








\section{Introduction}
Fiber-optic sensors have attracted significant attention due to their wide coverage area and numerous other advantages, such as robustness, remote operation, and high sensitivity \cite{Fang2012FundamentalsSensors}. Unlike static measurement techniques, distributed sensors also record fast temporal variations, thereby providing more comprehensive and dynamic information. Compared with traditional sensors, fiber-optic sensors are lightweight, compact, power-efficient, have a wide operational bandwidth, and offer fast response times due to the use of photonic elements. They are immune to electromagnetic interference, which makes them spoofing-free and capable of functioning reliably in faraway and harsh environments without any {\it{in-situ}} human intervention \cite{Kuznetsov2021FiberLiquids}, \cite{Zhang1992FibreParticles}. Due to these advantages, optical fiber based temperature \cite{Dakin1985DistributedDetector, Kuznetsov2009FibreopticCouplers, Liu2003ReviewTechnologies, Gorshkov2020DistributedScattering,Tanner2011High-resolutionDetectors,Liu2018Long-rangeFiber,Kuznetsov2017UltralongSensor,Li2020TemperatureRecognition}, pressure~\cite{Schenato2020DistributedSensors}, stress and deformations \cite{Feng2019TheSensing,Taranov2021DistributedFilters,Galkovski2021FundamentalBars}, rotation~\cite{Chen2023DistributedFiber}, electrical discharge~\cite{daCosta2020ElectricSensor}, acoustic \cite{Parker2014DistributedApplications, Shatalin1998InterferometricSensing,vanPutten2021NumericalFibers,Wang2020OpticalAlgorithm,He2020PerformanceDetection,Liokumovich2015FundamentalsConditions}, seismic~\cite{Fernandez-Ruiz2020DistributedMonitoring,Marra2018UltrastableCables}, and various other sensors have gained enormous demands.
Fiber-optic systems offer multiplexing capability, integrating multiple sensing fibers into a single interrogator that uses a common light source, optical components, and detection systems. This networked sensor is not only cost-effective but also power-efficient, reducing system size and minimizing differential systematics among all the channels. Recent advancements have enabled such systems to sense at every point along a single fiber and spatially resolve with an accuracy of a few meters, thereby replacing numerous discrete sensors, simplifying and scaling up the sensing network without compromising the accuracy and reliability \cite{Hartog2017AnSensors}. Easy to use fibre-optic sensors have been rapidly adopted across a wide range of research fields: particularly to sense the ground vibrations affecting large-scale detectors and networked experiments, e.g., particle accelerators, storage rings, radio-antenna arrays, geophysical studies \cite{Shatalin2021HighSensors,Li2015CurrentTool}, vertical seismic profiling \cite{Mestayer2011FieldMonitoring,Mateeva2013DistributedVSP, Mateeva2014DistributedProfiling}, microseismic studies \cite{Webster2013Micro-seismicSensing,GrandiKaram2013MicroseismicDAS}, gravitational wave detection~\cite{Hakimi2025FromDetection,Yu202550-kmInterference}; strategic applications: e.g., monitoring of hydraulic fracturing processes \cite{Molenaar2012FirstDiagnostics,Molenaar2012Real-TimeSensing,Molenaar2013FieldAnalyses}, perimeter surveillance \cite{Juarez2005DistributedSystem,Madsen2007IntruderSensor,Yu2015Phase-sensitiveDetection}, satellite free navigation; as well as industrial uses: e.g., health monitoring of flyover, railway tracks \cite{Merlo2017RunwaysOTDR}, and runways \cite{White2010ASystem}, early warnings~\cite{Marra2018UltrastableCables,Nakano2024MonitoringCable}, and many more. Their key strength lies in their ability to sense multiple parameters, spatially resolved continuous measurements over a large area, with a wide frequency bandwidth and high sensitivity. The reported optical fiber based distributed sensing relies on Rayleigh, Brillouin, and Raman scatterings of photons occurring from a perturbed fiber~\cite{Fang2012FundamentalsSensors,Hartog2017AnSensors,Lopez-Mercado2021ApplicationAnalysis}, where amplitude, frequency, and polarization of the scattered photons are influenced by changes in physical parameters, thereby enabling their measurement; at the same time, they are indistinguishable from unwanted scatterings arising from manufacturing defects of the fibers. We report a forward-propagating {\it{u}}ltra-{\it{l}}ow intrinsic phase-noise laser-based Distributed Acoustic Sensing (ulDAS) that utilizes a nearly monochromatic, ultra-low-drift continuous-wave (CW) probe laser and dual-self heterodyne to accurately determine the excess phase noise induced to it, which enhances the sensitivity compared to the traditional DAS~\cite{Huang:20,en16083494,9293371}. By exploiting standard telecom fibers, ulDAS achieves sub-meter localization of acoustic signals over a sub-millihertz-to-kilohertz bandwidth, redefining the capabilities of fiber-optic sensing for sophisticated applications and opening new avenues for exploring phenomena across vastly different temporal and spatial scales.
\section{Ultra-low Intrinsic Phase Noise Laser Based Distributed Acoustic Sensing (ulDAS)}
\begin{figure}
    \centering
    \begin{tabular}{@{}l@{} @{}l@{}}
        (a)\hspace{5pt} & \adjustbox{valign=t}{\includegraphics[width=0.4\linewidth]{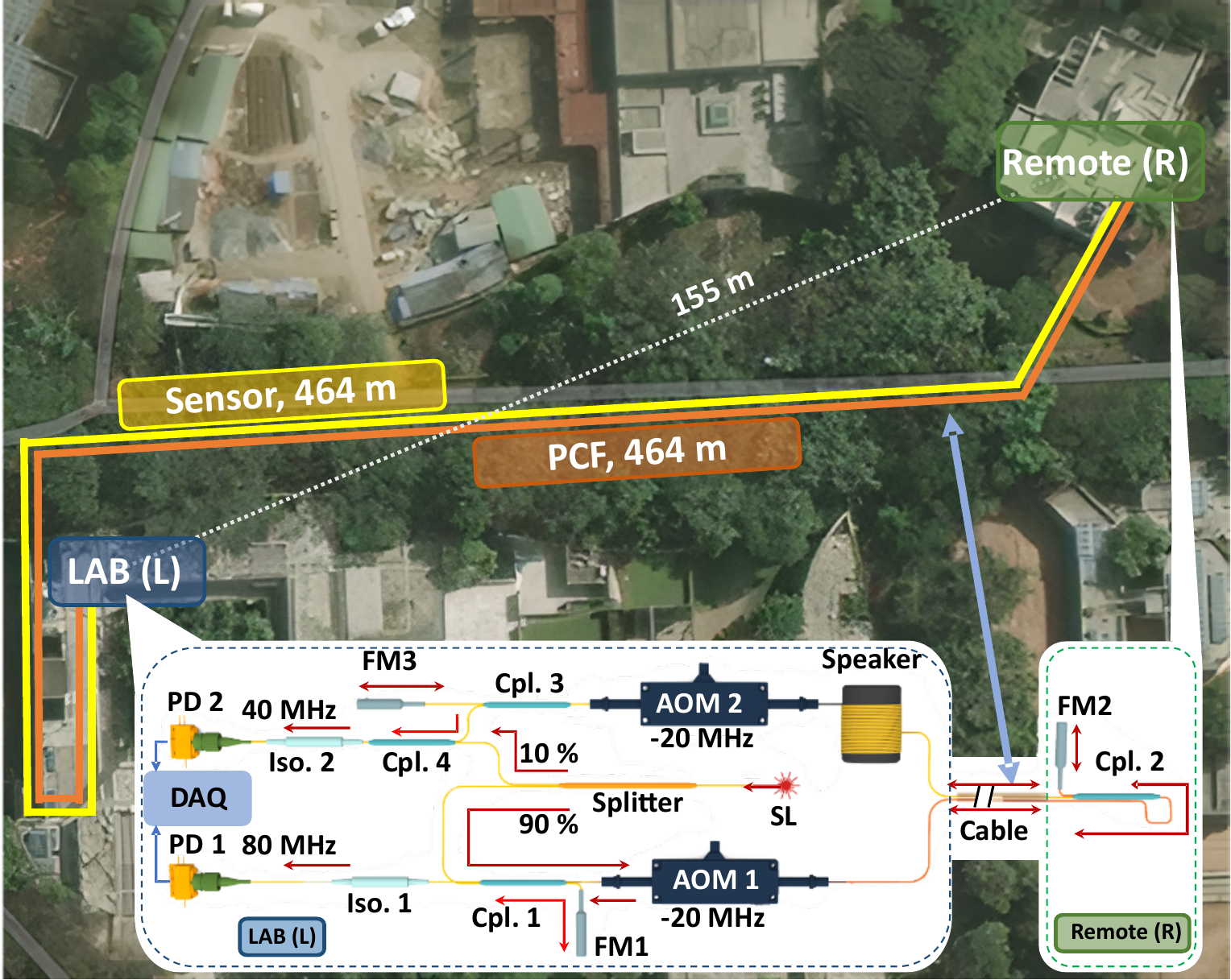}}\\ \\
        (b)\hspace{5pt} & \adjustbox{valign=t}{\includegraphics[width=0.4\linewidth]{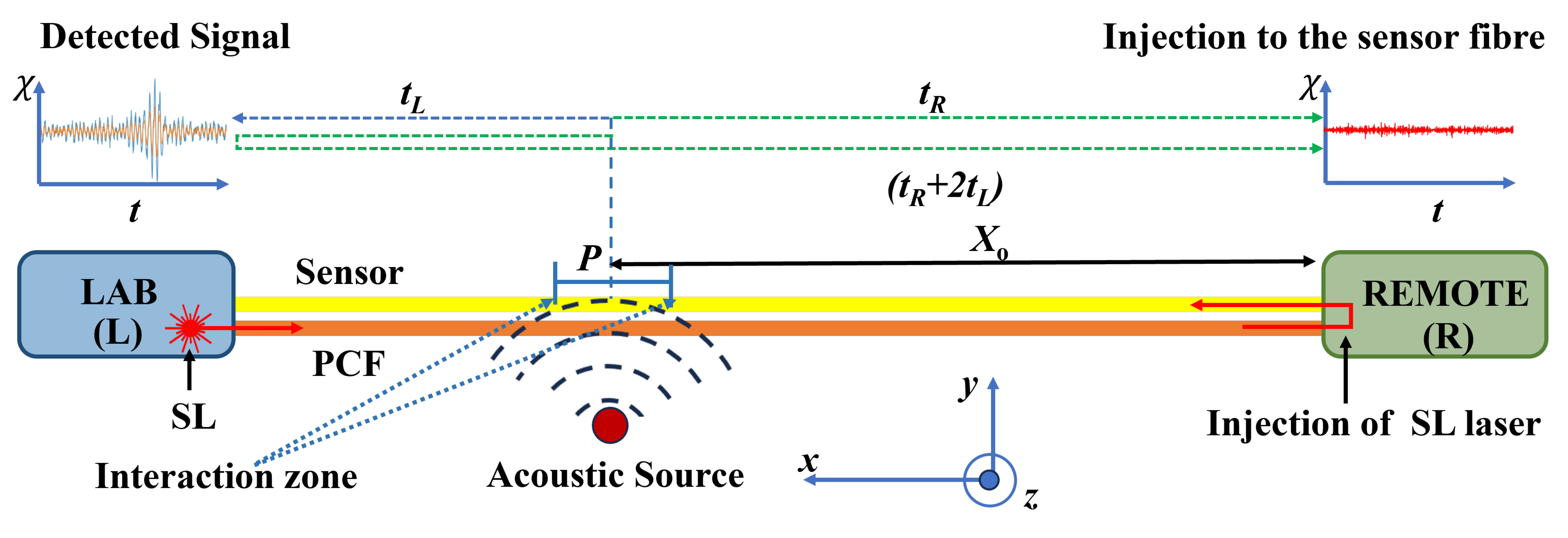}}\label{fig:schematic-model}\\ 
    \end{tabular}
    \caption{(a) Optical arrangement together with out-of-the-lab sensor and PCF fiber links connecting two distant locations, lab (L) and remote (R). Here, optical frequency reference (OFR), Coupler (Cpl), acousto optic modulator (AOM), Faraday mirror (FM), photodiode (PD),and isolator (Iso). (b) ulDAS schematic showing the time-delayed propagation of the in-loop and the out-of-loop signals upon experiencing any instantaneous acoustic signal.}
    \label{fig:setup-model}
\end{figure}
\begin{figure}
    \centering
    \includegraphics[width=0.4\linewidth]{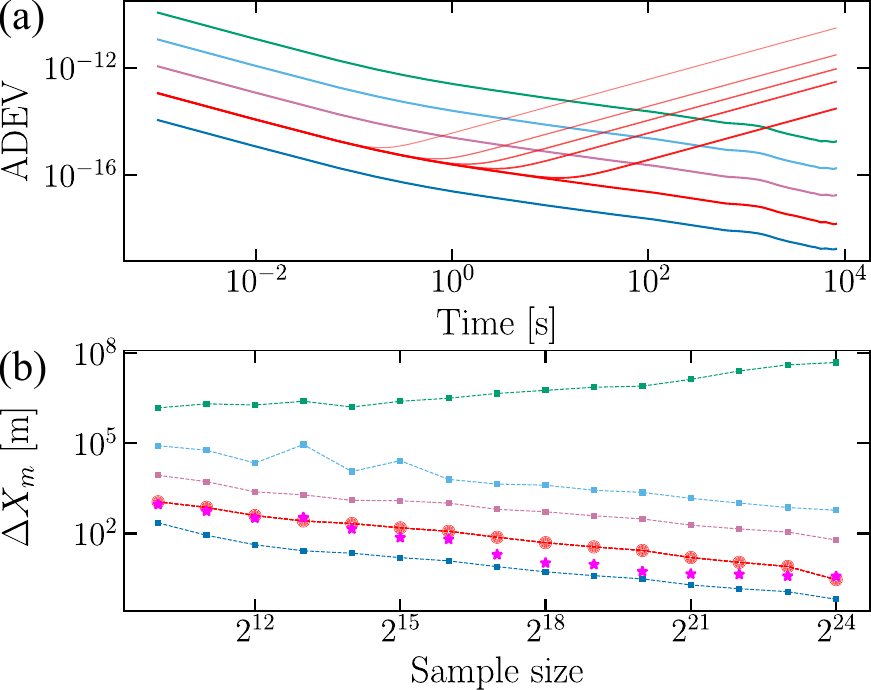 }
    \caption{(a) Alan deviation (ADEV) for a set of undrifted CW lasers having linewidth $\Delta\nu_L=$ 1 kHz (green), 0.1 kHz (cyan), 10 Hz (purple), 1 Hz (red), and 0.1 Hz (blue). ADEV of the laser having $\Delta\nu_L=1$ Hz is extended considering linear drifts $d\nu_L/dt=$ 1 Hz/s, 100 mHz/s, 33 mHz/s (closely matching the probe laser used in the setup), 10 mHz/s, and 1 mHz/s (light to dark red). (b) The estimated accuracy $\Delta X_m$ in determining the position of an acoustic source impinging on the sensor fiber for all the different lasers (color scheme follows). $\Delta X_m$ for the laser with $\Delta\nu_L=1$ Hz and $d\nu_L/dt=1-1000$ mHz are distinguished by smaller to larger circle diameters (red), therefore, independent of $d\nu_L/dt$. The experimental result for the probe laser used in ulDAS is also indicated (magenta).}
    \label{fig:laser-stability}
\end{figure}

The ulDAS is an end-to-end optical fiber-coupled system that runs from the lab (L) to a remote (R) site using a phase-coherent fiber (PCF)~\cite{Johnson2025FrequencyChannel} and a co-propagating, unstabilized fiber for sensing. The fiber links, along with the optical arrangement, are shown in Figure \ref{fig:setup-model}(a). A commercial system comprises a CW laser at 1550 nm wavelength stabilized using a high-finesse ultra-stable reference Fabry-Perot cavity to generate a nearly monochromatic $\sim1\,\rm{Hz}$ linewidth at $1\,\rm{s}$ and $33\,\rm{mHz/s}$ linearly drifting ultra-stable low phase noise laser~\cite{Johnson2025FrequencyChannel}. This probe laser provides about 20 mW optical power for the uLDAS, which is transported to R ($90\,\%$ power) via the PCF, where it is coupled to the sensing fiber, whereas the remaining $10\,\%$ is used as one optical frequency reference (OFR1). The $90\,\%$ is further split into $9:1$ ratio using a coupler (Cpl1), of which $90\,\%$ passes through an acousto optic modulator (AOM1) and $10\,\%$ is reflected by the Faraday mirror (FM1) and is used as the second reference OFR2. After the AOM1, light propagates to R through the PCF, where it is equally split into two by Cpl2; one of them is reflected by FM2 and returned to the lab via the PCF that is used for stabilizing this channel~\cite{Johnson2025FrequencyChannel}, and the other propagates to L through the sensing fiber upon frequency modulation by AOM2. That is again split into a $9:1$ ratio, of which $90\,\%$ is reflected by FM 3 and propagates back through AOM2, then sensing fiber $\to$ PCF, followed by AOM 1, and returns to L. The remaining $10\,\%$ ($\sim 2$ mW) interferes with OFR 1 at Cpl. 4, and the resultant beat frequency is measured using a fast photodiode (PD2), whereas the OFR2 and the light double-passed through the sensing fiber interfere at Cpl1, and the beat frequency is detected at PD1. Only $0.21~\mu$W of light after double-passing through the sensing fiber is available for beat detection, presently limiting the sensing length to 80 km, which can be extended using a high-power laser. Both AOMs operate at $20\,\rm{MHz}$, and their $-1$-order diffracted light is used. Optical isolators (ISO) at $-45\,\rm{dB}$ are used prior to connecting the beat signals to PD 1 and 2 to adequately suppress back-reflected photons. The PD1 and PD2, therefore, detects $\delta\nu_{\rm{in}}(t) = 80\,\rm{MHz}-\chi_{\rm{in}}(t)$ and $\delta\nu_{\rm{out}}(t) = 40\,\rm{MHz}-\chi_{\rm{out}}(t)$ beat frequencies~\cite{SumitGhosh2026SupplementaryPhotons}, respectively, which are recorded using a frequency counter~\cite{Krame2004ExtraRecorder} or an oscilloscope. Here $\chi_{\rm{in}}(t)$ and $\chi_{\rm{out}}(t)$ represent phase noise induced frequency excursions acquired by the probe laser resulting from environmental disturbance coupled to the sensing fiber, whereas the PCF, by virtue of its working, ideally does not add any noise to it~\cite{Johnson2025FrequencyChannel}. The single passed probe laser through PCF $\to$ sensor fibre (out-of-loop) producing $\delta\nu_{\rm{out}}(t)$ experiences the external perturbations once while it propogates through the sensing fibre, whereas, the PCF $\rightleftharpoons$ sensor fibre double passed (in-loop) producing $\delta\nu_{\rm{in}}(t)$ experiences the perturbation twice due to its to-and-fro propagation. Experiencing the sound wave twice by the probe laser is possible since light propagates at a speed six orders of magnitude faster than sound. However, in practice, the efficiency of the PCF differs from being an ideal phase-null stabilization~\cite{Johnson2025FrequencyChannel}, which is considered in the analysis.
The intrinsic phase $\Phi_L(t)$ of the probe laser upon passing through the sensing fiber is affected by any environmental perturbations and changed to $\Phi_P(t)$. An accurate measurement of $\Phi(t) = \Phi_P(t) - \Phi_L(t)$ is used in ulDAS, the details of which are given in Ref.~\cite{SumitGhosh2026SupplementaryPhotons}. We consider an $i^{\rm{th}}$ sinusoidal acoustic source $S(f_{S,i},t) = S_{\circ,i} \sin(2 \pi f_{S,i} t + \phi_{S,i})$ having amplitude $S_{\circ,i}$, frequency $f_{S,i}$ and phase $\phi_{S,i}$ originating at an unknown position thereafter propagating through the environmental medium and impinging on the sensing fibre at a position $P_i(X_{\circ,i})$ that is $X_{\circ,i}$ away from R (Figure \ref{fig:setup-model}b), which is resulting a frequency excursion $\chi(t) = (2\pi)^{-1}\,d\Phi(t)/dt$ to the probe laser's frequency. The laser propagates through the sensing fiber (SMF-28 Ultra) at a speed $c_f = c/n_{\rm{eff}}$, where $c$ is light speed in vacuum and $n_{\rm{eff}}=1.462$ is the effective group index of refraction of the fiber core at $1550\,\rm{nm}$. The in-loop circulation of the laser from $P_i \to R$ followed by $P_i \to L \to R$ occurs at a travel time $t_{R,i}$ and $t_{R,i} + 2t_{L,i}$, respectively. Therefore, the in-loop circulating the laser reaching R is twice affected by all $i$ sources impinging on the fiber at different $P_i$, and the resultant excursion is,
\begin{align}
    \chi_{\rm{in}}(t)&= 2\sum_i \chi_{\circ,i}
        \cos\bigl(2\pi f_{S,i}(t - t_{R,i}) - 2\pi f_{S,i}t_{L,i} + \phi_{S,i}\bigr)\notag \\
        &\quad\quad\quad\quad \times \cos\bigl(2\pi f_{S,i} t_{L,i}\bigr),
    \label{eq:in-loop}
\end{align}
whereas, the out-of-loop circulation from $P_i \to L$ taking time $t_{L,i}$ experiences $S(f_{S,i},t)$ once and the excursion is, 
\begin{equation}
    \chi_{\rm{out}}(t) = \sum_i \chi_{\circ,i}\cos\bigl(2\pi f_{S,i}(t -t_{L,i}) + \phi_{S,i}\bigr).
      \label{eq:out-of-loop}
\end{equation}
The beat frequencies $\delta\nu_{in}(t)$ and $\delta\nu_{out}(t)$ are further processed~\cite{SumitGhosh2026SupplementaryPhotons} to extract the mean phase difference $\bar{\Delta\phi_i}$ between the in-loop and out-of-loop waves for each $f_{S,i}$, which is used to determine the mean locations $P_i(\bar{X}_{m,i})$ as,
\begin{align}
    \bar{X}_{m,i}  = \frac{c}{n_{\rm{eff}}}\cdot\frac{\bar{\Delta\phi_i}}{2\pi f_{S,i}}.
    \label{eq:get_position}
\end{align}
The precision $\Delta X_{m,i}$ in determining $P_i$ depends on the measurement inaccuracy of $f_{S,i}$ and the standard deviation of $\bar{\Delta\phi_i}$. Unlike the $\phi\mathrm{-OTDR}$ based DAS, the ulDAS detects beat frequencies proportional to the instantaneous optical frequency shift of the probe laser rather than measuring the optical phase modulo $2\pi$; which therefore can be counted continuously without the modulo ambiguity, so the time derivative of phase (i.e., frequency) yields an unambiguous measure of perturbation-induced optical path length change~\cite{Newbury2007Low-noiseInvited}. The use of an ultra-narrow linewidth probe laser enables high-accuracy measurements due to its low $\Phi_L$ and mHz-level resolution in detecting $f_{S,i}$, as demonstrated through numerical simulations and experimentally validated. For the simulation, we begin with a time-dependent laser frequency array resembling a CW laser, characterized by particular linewidths $\Delta\nu_L(t)$ and drifts $d\nu_L/dt$~\cite{SumitGhosh2026SupplementaryPhotons}. Allan deviations (ADEV) for these probe lasers' fractional frequency $\Delta\nu_L/\nu_L(t)$ are shown in Figure~\ref{fig:laser-stability}(a). Practically for any laser $d\nu_L/dt \neq 0$, however, the drift can be very low and linear by referencing it to an ultrastable Fabry-Perot cavity~\cite{Banerjee2023ModellingCavity} and using low noise servo control~\cite{Johnson2025AnLockBox}. On the other hand, the coherence property of a laser improves with ultra-narrow $\Delta\nu_L$, which is achieved by using a high finesse Fabry-Perot cavity. The probe laser used in our experiment corresponds to $\Delta \nu_L \approx 1\,\rm{Hz}$ and $d\nu_L/dt = 33\,\rm{mHz/s}$, therefore highly coherent and ultrastable during the sensing timescale. We then numerically mimic the ulDAS, considering $f_S = 36\,\rm{Hz}$, $X_\circ = 450\,\rm{m}$ producing $\chi_{out}=100\,\rm{Hz}$, as an example, and the simulated accuracies $\Delta X_m$ in determining $X_\circ$ i.e. $\bar{X}_m$ are depicted in Figure~\ref{fig:laser-stability}(b). This shows that a higher accuracy in $\bar{X}_m$ can be achieved with narrower $\Delta\nu_L$; however, it does not depend on $d\nu_L/dt$ as long as the propagation time, $\tau$, through the sensing fiber satisfies $\tau \cdot d\nu_L/dt <<\Delta\nu_L$. Therefore, for the ulDAS, a low- and linear-$d\nu_L/dt$ laser is desired to scale up the sensing length, as the coherence length increases with narrower $\Delta\nu_L$ and coherence among the probe laser photons is maintained.
\section{Results and Discussion}
\begin{figure}[h]
    \centering
    \includegraphics[width=0.4\linewidth]{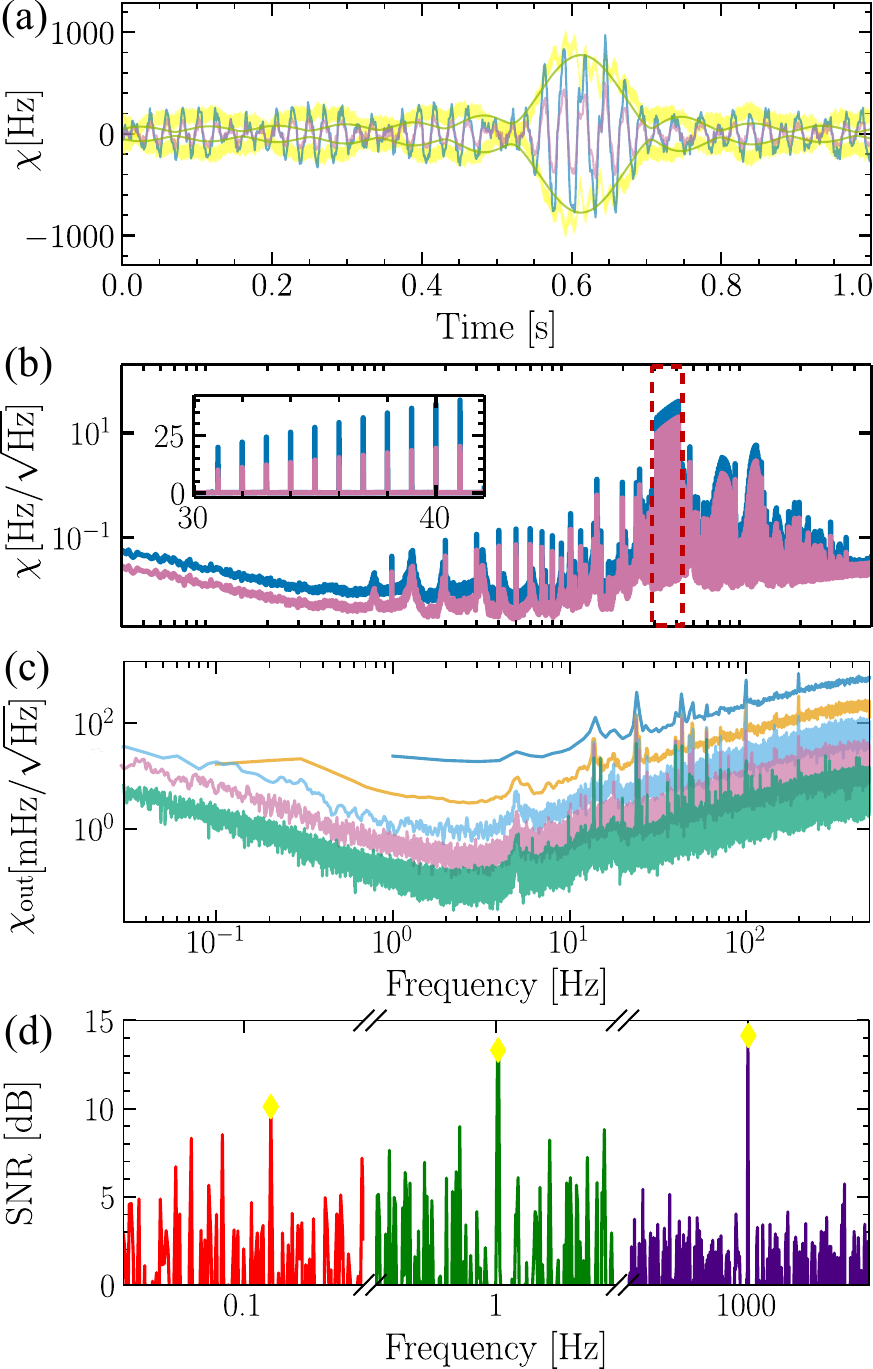}
    \caption{Out-of-loop $\chi_{\rm{out}}$ (magenta), and in-loop $\chi_{\rm{in}}$ (blue) typical recorded data: (a) in the time domain, where the envelop is modeled by phase matching of the traveling acoustic waves considering only the markers (gray), and all frequencies (yellow); (b) in the frequency domain, where markers are segregated in a box (red-dashed) and their zoomed view (inset). (c) System noise recorded in the out-of-loop signal using a 1 m sensing fiber for sampling times of 1 s (blue), 10 s (yellow), $10^2$ s (cyan), $10^3$ s (magenta), and $10^4$ s (green). (d) Detection of $0.1\,\rm{Hz}$ (red), $1\,\rm{Hz}$ (green), and $1\,\rm{kHz}$ (violet) acoustic frequencies, which are produced using external shakers, where the respective peaks are indicated (yellow).}
    \label{fig:preliminary}
\end{figure}
\begin{figure}
    \centering
    \includegraphics[width=0.4\linewidth]{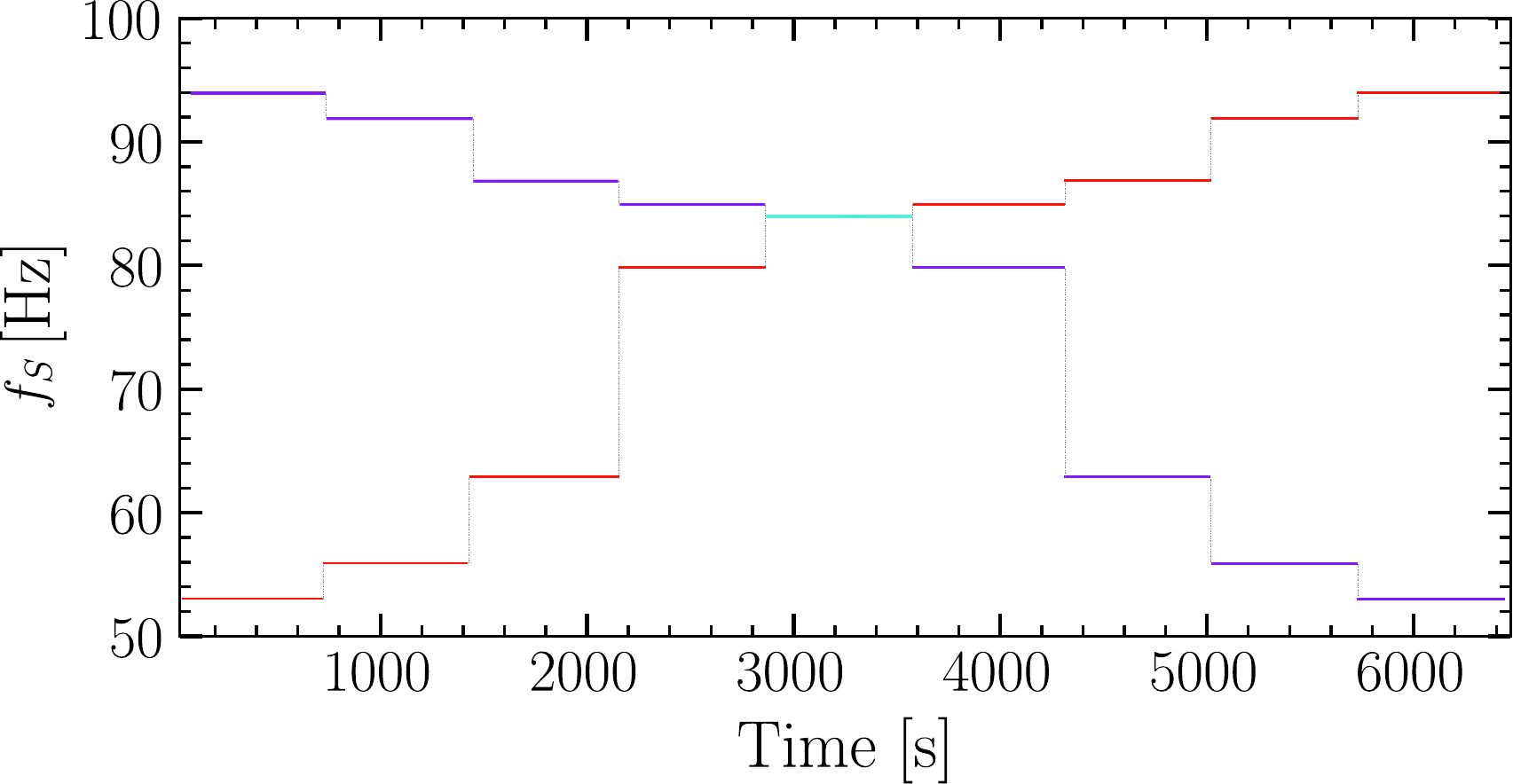}
    \caption{ulDAS's ability for distributed sensing: determining positions $\bar{X}_m^1$, and $\bar{X}_m^2$ of the two external acoustic sources placed at $P_1(X_\circ^1=6\,\rm{m})$ (red), and $P_2(X_\circ^2=9233\,\rm{m})$ (purple), respectively, and operated simultaneously at different frequencies except in their midway of tuning when both produce 83 Hz (cyan).}
    \label{fig:distributed-test}
\end{figure}
\begin{figure}
    \centering
    \includegraphics[width=0.4\linewidth]{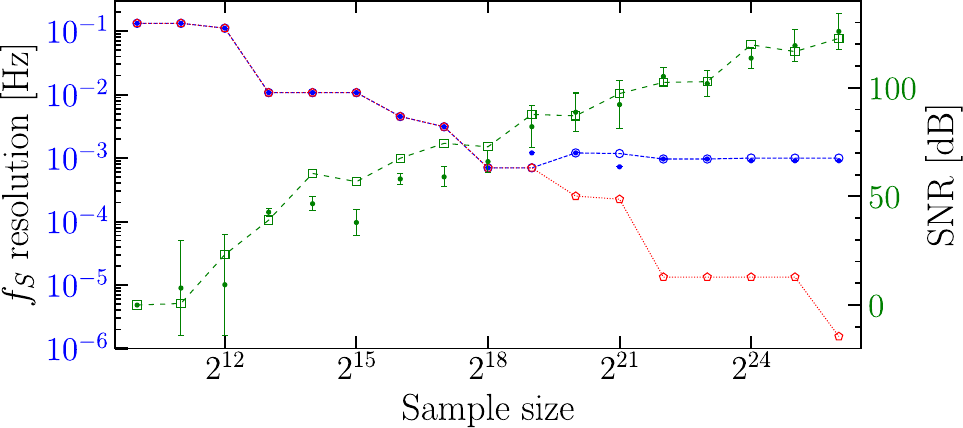}
    \caption{Experimental and simulated values are distinguished by filled and opaque markers, respectively. Frequencies (red, blue) are better resolved, and SNR (green) improves with an increasing sample size. In practice, $f_S$ is not monochromatic (red pentagon); instead, the simulation matches the measurement for 1 mHz intrinsic linewidth (blue circle). The simulations are carried out considering experimental parameters, i.e., a marker of 36 Hz producing a fixed excursion of 15.3 Hz.}
    \label{fig:frequency-resolution}
\end{figure}

The beat frequencies are recorded at a $1\,\rm{kHz}$ sampling rate and the ac components in these, $\chi_{\rm{in}}(t)$ and $\chi_{\rm{out}}(t)$, as shown in Figure~\ref{fig:preliminary}(a), are relevant to extract the desired acoustic or seismic information~\cite{SumitGhosh2026SupplementaryPhotons}. Fast Fourier Transform (FFT) of $\chi_{\rm{in}}(t)$ and $\chi_{\rm{out}}(t)$ generates $f_{S,i}$ components (Eqs. \ref{eq:in-loop} and \ref{eq:out-of-loop}). To benchmark the ulDAS, we simultaneously inject eleven distinct frequencies $f_{S,i}=31:1:41\,\rm{Hz}$ at $P(X_\circ=450\,\rm{m})$ into the sensor fiber using a speaker. Their strengths $S_{\circ,i}$ can be group-controlled such that the resulting $\chi_{out,i} = \kappa_i S_{\circ,i}$ can be varied from $0.1\,\rm{Hz}$ to $200\,\rm{kHz}$. Here, $\kappa_i$ is the coupling factor effective to the probe laser, which depends on source strength and their relative separation from the sensor fiber, which is enhanced for these markers by wrapping 15 turns of a $2\,\rm{m}$ fiber on the speaker. This way, their resulting perturbations on the probe laser are boosted, distinguishing them from environmental residuals that match the marker frequencies. The detected markers, along with other available frequencies, are shown in Figure~\ref{fig:preliminary}(b), where different excursions at all the markers are an artifact of the speaker producing a frequency-dependent $S_{\circ,i}$. From this, the measured value of $\chi_{\rm{in}}/\chi_{\rm{out}}$ is $1.999946(27)$, which ideally has to be 2, therefore, confirms an efficient operation of the PCF. To understand the time varying behavior of the excursions, we modeled the envelope of $\chi_{in}$, as shown in Figure~\ref{fig:preliminary}(a), by parameterizing the phase matching among all $\phi_{S,i}$, once considering only the markers, then considering all acoustic components generated from FFT (Figure~\ref{fig:preliminary}(b)). The latter one undoubtedly explains the envelope better, fostering a confident understanding of the ulDAS. Figure~\ref{fig:preliminary}(c) shows the sensitivity spectrum of the ulDAS, i.e., the system noise essentially contributed by optics and electronics captured using a $1\,\rm{m}$ sensor fiber for different integration times. This is about a factor of three better than the best reported optical fiber-based DAS result~\cite{Li2024CoherentlyMicrocombs}. Figure \ref{fig:preliminary}(d) shows acoustic detection at $f_{S}=0.1\,\rm{Hz}$, $1\,\rm{Hz}$, and $1\,\rm{kHz}$, as a few examples, even though non-acoustic (pressure variations) $0.01\,\rm{Hz}$ signals are detected using ulDAS.
In comparison, commercial mechanical sensors operate only above $10 \, \rm{mHz}$~\cite{Nofal2015AssessmentResponses}, and, moreover, lack distributed sensing capability and frequently require load-balancing calibration. To demonstrate the distributed nature of the ulDAS, we extended the sensing length using fiber spools and placed two speakers at geographically separated locations $P_1(X_\circ^1=6\,\rm{m})$ and $P_2(X_\circ^2=9233\,\rm{m})$, respectively, which are then operated simultaneously at different frequencies $f_S^1$ and $f_S^2$, respectively. We tuned $f_S^1$ and $f_S^2$ both in steps within a band $53 - 95\,\rm{Hz}$ such that $f_S^1$ is changed in increasing order starting at $53\,\rm{Hz}$, whereas $f_S^2$ is in decreasing order starting at $95\,\rm{Hz}$, and in between at $f_S^1=f_S^2=83\,\rm{Hz}$ they cross over. Figure~\ref{fig:distributed-test} shows the ability of the ulDAS to detect $f_S^1$ and $f_S^2$ simultaneously, therefore clearly demonstrating its distributed sensing capability. We distinctly detect their individual mean positions $\bar{X}_m^1=9.4\pm10.4\,\rm{m}$ and $\bar{X}_m^2=9231.6\pm10.7\,\rm{m}$, except at the cross over of 83 Hz. The large uncertainties associated with $\bar{X}_m^1$ and $\bar{X}_m^2$ appear due to cross-talk that becomes prominent while using the fiber spool and strong $S_\circ$, which was a deliberate choice to operate ulDAS at a smaller sample size (faster data taking) for each $f_S^1$ and $f_S^2$ since the underlying motivation is to demonstrate its distributed sensing nature only. It is observed that the cross-talk-induced artifact observed in a spool fiber due to physical coupling and stress transfer among adjacent fiber layers in the spool disappears in geographically distributed fiber links. During the simultaneous occurrence of identical frequencies in different locations, the probe laser acquires a cumulative $\bar{\Delta\phi}$ resulting from each of those, which are then indistinguishable by the FFT; therefore, the ulDAS senses their average location (Figure \ref{fig:distributed-test}). In the current setup we demonstrated a sensing length of up to 80 km (using spools), which is limited by the available probe laser power, and is approximately twice that of any other optical fiber-based DAS without using special techniques, e.g., low loss special fiber, introducing either scattering centers or active powered bi-directional repeaters, otherwise using complex digital signal processing (DSP) for phase recovery, yet demonstrates a few-m spatial resolution~\cite{Zhu2022DistributedTrends}.
\begin{figure}
    \centering
    \includegraphics[width=0.4\linewidth]{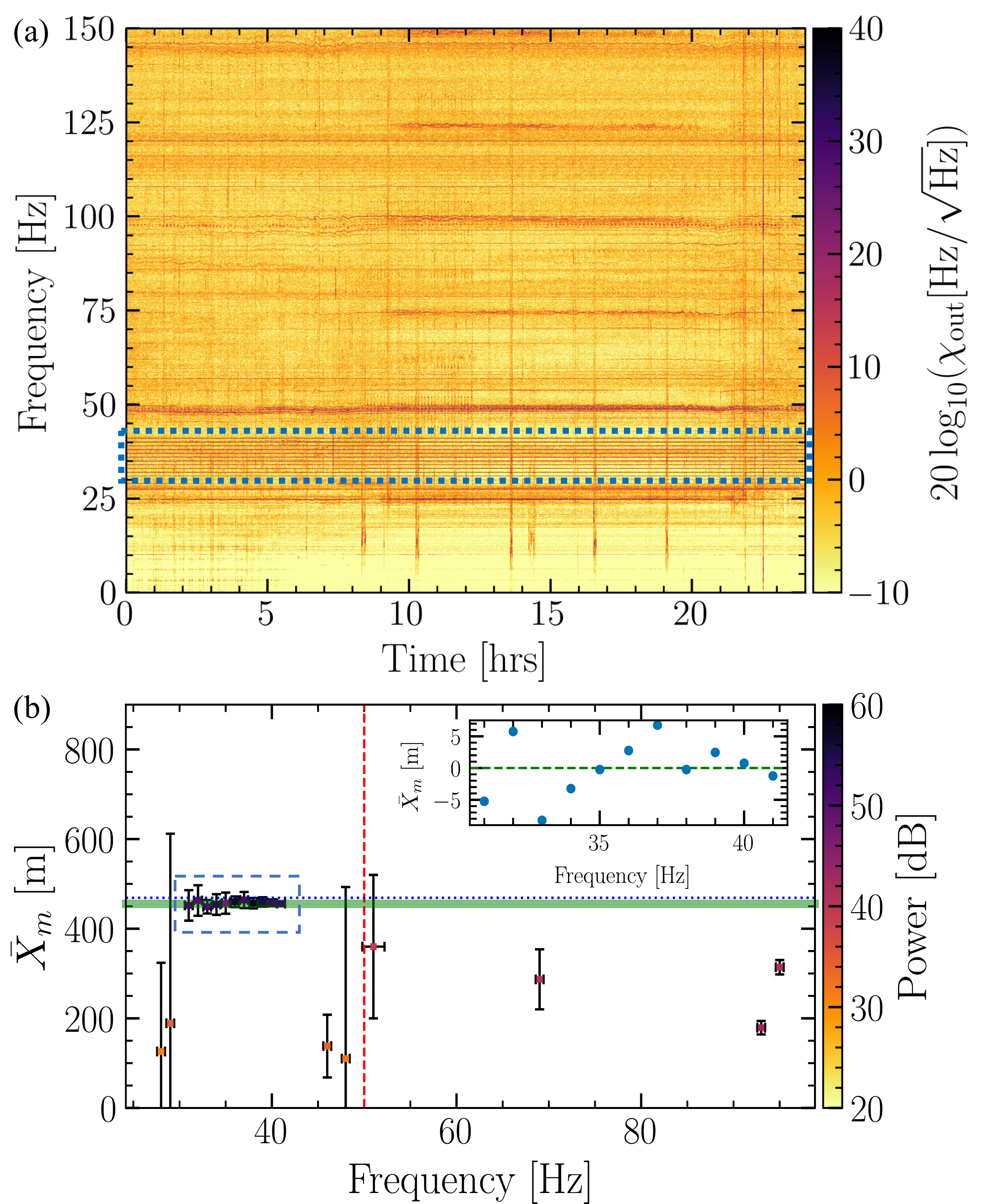}
    \caption{(a) An example spectrogram of the ulDAS detected acoustic sources where the markers are segregated in a box (blue dashed). (b) Measured locations $\bar{X}_m$ for some of the unidentified sources, along with markers (blue dashed box). Stronger source locations are better position resolved; otherwise, they impinge on longer lengths of the sensing fiber, whereas frequency error bars indicate the source bandwidth. $\bar{X}_m$ of the markers (inset), even though they are generated at a fixed $X_\circ$, differs since they are produced at varying strengths by the speaker. The red dotted line corresponds to 50 Hz, the green band represents the placement of the speaker, where the width corresponds to 2 m of fiber wound on it, and the blue dotted line represents the length of the sensing fiber.}                              
    \label{fig:spectrogram_deployed}
\end{figure}
Upon benchmarking the ulDAS, we operated it in an out-of-lab environment using a $464\,\rm{m}$ long field-deployed sensor fibre connecting two different buildings, as shown in Figure~\ref{fig:setup-model}(a). The recorded spectrogram is depicted in Figure~\ref{fig:spectrogram_deployed}(a), showing detection of acoustic frequencies and ground vibrations from unknown sources along with the markers placed at $X_\circ=459\,\rm{m}$ and their harmonics. The observed stray frequencies, originating from unidentified sources, have varying strengths and appear either as a pulse or for a certain duration; some are sequential, while others are present throughout the data-taking period. Identifying the respective sources and analyzing their properties is not the focus of this article; however, the throughout present $50\,\rm{Hz}$ signal originating from the AC power lines is easily identifiable. Figure~\ref{fig:spectrogram_deployed}(b) shows measured locations, $\bar{X}_m\pm\Delta X_m$ for some of these detected frequencies along with all the markers for a fixed sample size of $2^{18}$ and each of which is integrated over $1\,\rm{ms}$. All the markers originating at $X_\circ = 459\,\rm{m}$ are measured to be at an average location of $\bar{X}_m = 459.4\,\rm{m}$. However, each of their individual $\bar{X}_{m,i}$ differs from $\bar{X}_m$ with a varying $\Delta X_{m,i}$ since the speaker produces them at different strengths $S_{\circ,i}$ (inset Figure~\ref{fig:preliminary}(b)). For the other frequencies, $\Delta X_{m,i}$ varies even though all of them are detected for a fixed sample size, due to their different strengths, which is explained in the later section. Additionally, if the waves interact over a longer length with the sensing fiber, typically for a far-away or elongated source, they also result in a larger $\Delta X_{m,i}$. A network of ulDAS is expected to give a better understanding of the source location. 
The ulDAS detected resolution in $f_S$ and signal-to-noise ratio (SNR) improves with increasing sample size, as shown in Figure~\ref{fig:frequency-resolution}, which is obtained using a marker at $f_S = 36\,\rm{Hz}$ and setting its strength such that $\chi_{out} = 15.3\,\rm{Hz}$. Experimental results are also explained theoretically, considering the experiment analogue that is a sinusoidal perturbation at $36\,\rm{Hz}$, $\chi_\circ = 15.3\,\rm{Hz}$, $\phi_S = 0$, $t_L$ and $t_R$ corresponding to $P(X_\circ = 459\,\rm{m})$ to construct the corresponding $\chi_{out}(t)$ array (Eq.~\ref{eq:out-of-loop}) for $t$ being $0$ to varying sampling time (i.e., sample size $\times$ 1 ms). 
Instead of $f_S$ being ideally monochromatic, considering a practical $1\,\rm{mHz}$ linewidth, which simply can arise due to random noise, matches the experimental data (Figure~\ref{fig:frequency-resolution}). The minimum required sample size for the best possible resolution in $f_S$ is independent of signal strength and depends only on the sampling time, as determined by our model and verified experimentally.
\begin{figure}
    \centering
    \includegraphics[width=0.4\linewidth]{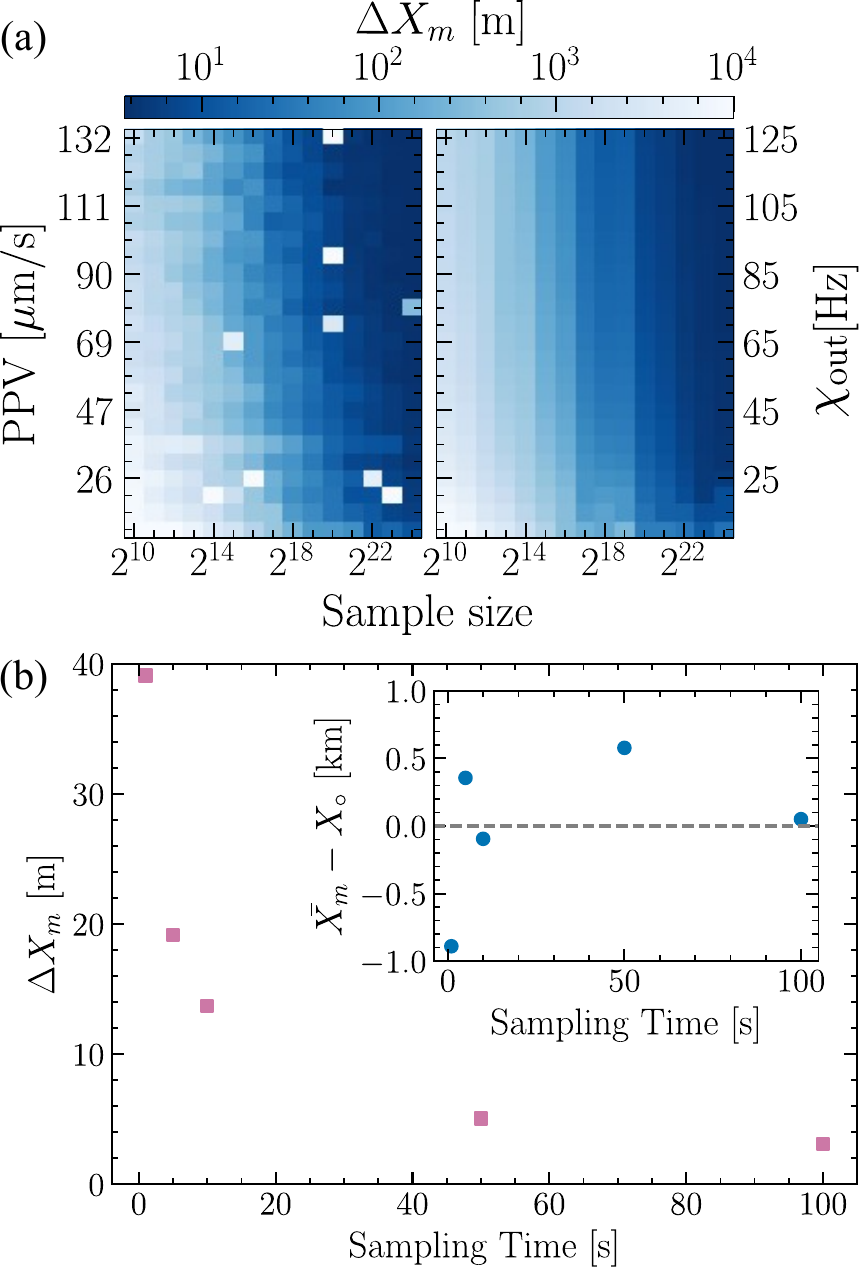}
    \caption{(a) Experimentally measured (left) and simulated (right) $\Delta X_m$ in determining $\bar{X}_m$, which essentially reaches to the system limited resolution. A smaller sample size can localize to its best limit for strong sources and vice versa. (b) The characteristic timescale of localization for a loud source producing a 1 kHz excursion at a 36 Hz marker, for example, is examined by placing the speaker at 918 m, 9.2 km, 21.3 km, and 22.7 km for consistency checks. Results for all four lengths overlap in the scale of this plot. Deviations of their average detected locations (averaged over 100 runs) from the actual speaker position are shown in the inset.}
    \label{fig:strong-weak-localisation}
\end{figure}
It is experimentally observed that $P(X_\circ)$ can be accurately localized even using a small sample size for stronger excursions; however, a large sample size is required for a weak signal. In the experiment, $f_S=36\,\mathrm{Hz}$ marker is placed at $X_\circ = 459\,\mathrm{m}$ in the deployed fiber; $\chi_\mathrm{out}(t)$ and $\chi_\mathrm{in}(t)$ are recorded over several hours for different values of excursions produced by varying the speaker's strength. From each time series excursion data for a fixed strength, random sets are selected for $2^n$ sample size for $n=10:1:24$ to estimate the corresponding $\bar{X}_m$ and associated standard deviation $\Delta X_m$ for each $n$. This is performed for all recorded $\chi_\mathrm{out}(t)$ and $\chi_\mathrm{in}(t)$, and the obtained results are depicted in Figure~\ref{fig:strong-weak-localisation}(a-left). To perform the analogue simulation, we begin by creating time arrays of in-loop and out-of-loop circulating laser frequencies $\nu_L^\mathrm{in}(t)$, and $\nu_L^\mathrm{out}(t)$, respectively, perturbed by the external sources~\cite{SumitGhosh2026SupplementaryPhotons}. For this, $\chi_\mathrm{in}(t)$ and $\chi_\mathrm{out}(t)$ are experimentally measured and the additional broadening-cum-drift of the probe laser $\Delta\nu_{PCF}$ due to its travel through PCF is constructed considering the laser parameters $\Delta\nu_L = 1\,\mathrm{Hz}$ and $d\nu_L/dt = 33\,\rm {mHz/s}$ matching to the probe laser used in this experiment. Therefore, the measured excursions also contain an additional $\Delta\nu_{PCF}$, which are sampled to a $2^n$-scale in a similar way the experimental data is processed, and the calculated $\Delta X_m$ values are depicted in Figure~\ref{fig:strong-weak-localisation}(a-right). 
Both the experimental results and numerical simulations are in excellent agreement, demonstrating a minimum resolvable $\Delta X_m =\pm\,0.85\,\mathrm{m}$. This represents nearly a threefold improvement over previously reported optical fiber–based DAS systems implemented on deployed fibers~\cite{Parker2014DistributedApplications}, and more than an order-of-magnitude enhancement for comparable sensing lengths, where spatial resolution typically degrades with increasing fiber length~\cite{RAHMAN2024110983}. To assess the effectiveness of monochromaticity and stability of a laser to be used as a probe, we repeated the simulations for a variety of laser parameters, and the experimental result best matches the simulation corresponding to the characteristics of the probe laser used in the setup  (Figure~\ref{fig:laser-stability}). This shows that $\Delta\nu_{PCF}$ has a negligible effect on the ulDAS resolution when using an ultranarrow linewidth laser, but it deviates significantly for a spectrally broadened (noisy) laser; therefore, it enhances overall sensitivity and builds confidence in the numerical simulations. Further, for the consistency check, $\chi_{out}$ is kept fixed to $1\,\mathrm{kHz}$ that scales to $1\,\mathrm{mm/s}$ of peak particle velocity (PPV); and $\Delta X_m$ is extracted for different sampling times, which is then repeated by changing the marker position $X_\circ$ to 918 m, 9.2 km, 21.3 km, and 22.7 km by adding fiber spools. The measured $\Delta X_m$ for all different $X_\circ$ are shown in Figure~\ref{fig:strong-weak-localisation}(b), and their indistinguishability (in this scale) confirms the scalability of the ulDAS. Above a threshold sampling time for this given $\chi_{out}$, the most accurate measurement of $\bar{X}_m$ i.e. $|\bar{X}_m - X_\circ|$ is obtained to be $0.5\,\mathrm{m}$, which is well within the ulDAS resolution of $\Delta X_m =\pm\,0.85\,\mathrm{m}$.
\begin{figure}
    \centering
    \includegraphics[width=0.4\linewidth]{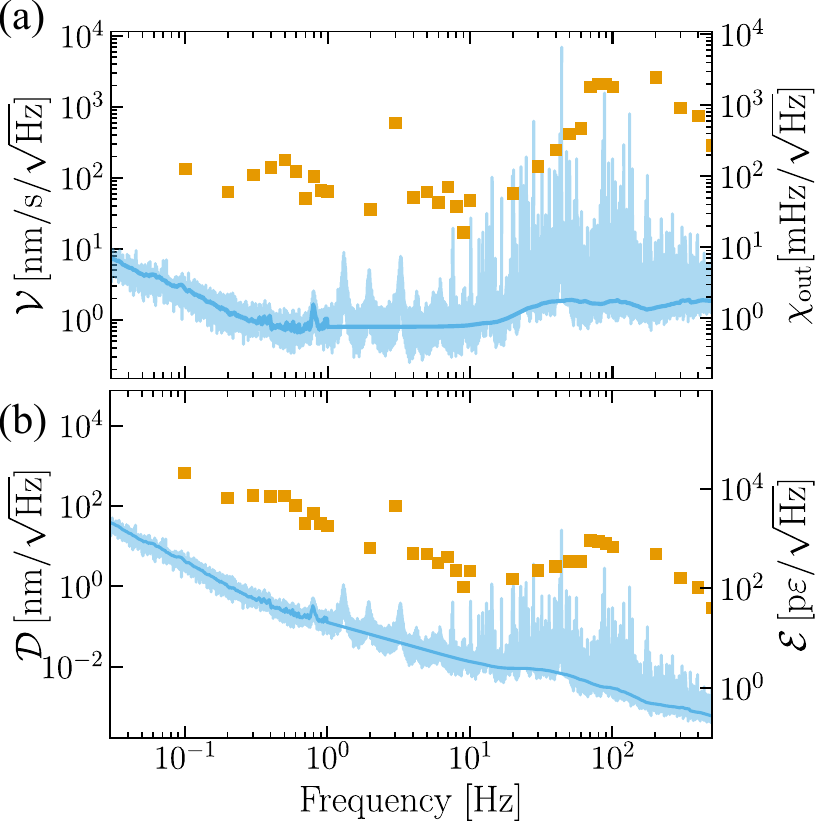}
    \caption{System limited detection sensitivity of ulDAS (blue), along with residual acoustics (light blue), measured using the field-deployed fiber. External shakers are used at their lowest excursion levels over a bandwidth of 0.1 Hz to 1 kHz, and properties (a) peak particle velocity $\nu$, (b) displacement $\mathcal{D}$, and strain $\epsilon$ are shown (orange).}
    \label{fig:noise-floor}
\end{figure}
Displacement $\mathcal{D}$, PPV $\nu$, and strain $\epsilon$, which characterize seismic and acoustic waves, are extracted from $\chi_{out}(t)$, and $\chi_{in}(t)$~\cite{SumitGhosh2026SupplementaryPhotons}. The noise limited threshold sensitivities are determined to be $\nu = 2.4\;\rm{nm/s}$, $\mathcal{D} = 380\;\rm{fm}$, and $\epsilon = 190\times 10^{-15}$ measured at $f_S = 1\;\rm{kHz}$, which is nearly factor of three improvement compared to the earlier reported $560\times 10^{-15}$ in a deployed optical fiber based DAS~\cite{Li2024CoherentlyMicrocombs}. External shakers are used to produce their lowest possible excursions over 0.1 to 1000 Hz, and the sensing results are shown in Figure~\ref{fig:noise-floor}(a-b). The ulDAS is capable of detecting $f_S$ for $\chi_{out} \geq 4\;\rm{mHz}$, whereas, their position $P(\bar{X}_m)$ determination requires a minimum $\chi_{out}$ of 9 Hz whose accuracy gets improved for stronger $\chi_{out}$. The sensing bandwidth of the ulDAS is $0.1\;\rm{mHz} - 1\;\rm{kHz}$; within which shaker-induced signals are detected $\geq 0.1\;\rm{Hz}$, whereas slow temperature and pressure variations are detected at the lower range.
\section{Conclusion}
Frequency sensitivity, along with position resolution, is significantly improved in ulDAS by using a low intrinsic phase noise narrow linewidth ultrastable forward-propagating CW laser and implementing a dual self-heterodyne detection technique. Thereby, ulDAS sets a new benchmark for distributed sensing compared to earlier reported interferometric techniques, such as dual Mach-Zehnder~\cite{Huang:20}, dual Sagnac~\cite{en16083494} and dual optical path and their relative time delay~\cite{9293371} based techniques. The dual self-heterodyne scheme with a slow- linearly drifting probe laser renders the ulDAS inherently drift-free, and common-mode rejection enhances the sensitivity. The active noise cancellation enabled by phase-coherent fiber (PCF) implementation~\cite{Johnson2025FrequencyChannel} helps determine the near-absolute noise level of a deployed fiber, unlike other fiber-optic DAS techniques, which require the tedious installation of a sensing fiber in a deep scientific borehole. The present demonstrated operational length is 80 km, which can be scaled up using a high-power laser together with single-photon avalanche detectors, and bi-directional repeaters can be used for long-haul fibers. Therefore, ulDAS holds great promise for underground and underwater surveillance, in addition to the typical DAS applications. The ulDAS can be used to accurately monitor ground vibrations, especially at low frequencies, enabling real-time acquisition of effective noise mitigation in the gravitational-wave interferometer arms and possibly extending its present bandwidth~\cite{Coughlin2016TowardsLIGO}. Using a phase-squeezed probe laser is the path forward for quantum-enhanced DAS to further improve its sensitivity, potentially opening new platforms for dark matter searches~\cite{Manley2023SearchingFibers} and fiber-based gravitational wave detectors\cite{Yu202550-kmInterference,Hakimi2025FromDetection}, biomedical diagnostics~\cite{Ashraf2025OpticalReview}, and soft-landing technologies.    

\medskip
\textbf{Supplementary Information} \par 
Supplementary Information is appended to the manuscript.

\medskip
\textbf{Acknowledgements} \par 
We acknowledge the financial support provided by the Department of Science and Technology (DST), Government of India, through the Quantum Enabled Science and Technology (QuEST) programme. We are grateful to the Inter-University Centre for Astronomy and Astrophysics (IUCAA) for providing the High-Performance Computing (HPC) facilities essential to this work. Support from the Chanakya Undergraduate Fellowship is also gratefully acknowledged. Finally, we extend our sincere thanks to Prafull Barathe and Sagar Bhosale for their invaluable technical assistance with the fiber installation and constant support.

\bibliographystyle{MSP}
\bibliography{references}
\end{document}


\pagestyle{fancy}
\rhead{\includegraphics[width=2.5cm]{no-logo.png}}

\title{Supplementary Information: High-Sensitivity Continuous-Wave Distributed Acoustic Sensing Enabled by an Ultra-Low Phase Noise Laser}

\maketitle


\author{Sumit Ghosh},
\author{Stanley Johnson},
\author{Shivaraj Kandhasamy}, and
\author{Subhadeep De*}



\begin{affiliations}
Inter-University Centre for Astronomy and Astrophysics (IUCAA),\\
Post bag 4, Ganeshkhind, Pune, 411007, Maharashtra, India.\\
Email Address: subhadeep@iucaa.in*

\end{affiliations}



\setcounter{section}{0}
\renewcommand{\thesection}{\Alph{section}}
\section{Theory of {\it{u}}ltra-{\it{l}}ow intrinsic phase-noise laser-based Distributed Acoustic Sensing (ulDAS)}

In this section, we describe the detailed mathematical formulation of the {\it{u}}ltra-{\it{l}}ow intrinsic phase-noise laser-based Distributed Acoustic Sensing (ulDAS) experiment. The electromagnetic formulation of the nearly monochromatic, ultra-low-drift continuous-wave (CW) probe laser at a frequency $\nu_L$ is,
\begin{equation}
    E(t) = E_\circ e^{i(2\pi\nu_Lt + \Phi_\circ)},
\end{equation}
where $E_\circ$ is the amplitude $\Phi_\circ$ is the intrinsic phase noise of the probe laser. In the experiment, the probe laser single and double passes through two AOMs 1 and 2 for the out-of-loop and in-loop circulations, respectively, as shown in Figure~\ref{fig:setup-model}(b) in the manuscript. Each AOM during a single pass of the laser, downshifts $\nu_L$ by $20\,\rm{MHz}$. Therefore, after traveling through an unperturbed sensing optical fiber of length $L_\circ$, the modified laser frequency for in-loop circulation is,
\begin{equation}
    \nu_L^{\rm{in}} = \nu_L - 80\,\mathrm{MHz},
    \label{eq:ideal_80mhz}
\end{equation}
and for the out-of-loop circulation it becomes,
\begin{equation}
    \nu_L^{\mathrm{out}} = \nu_L - 40\,\mathrm{MHz}.
    \label{eq:ideal_40mhz}
\end{equation}
Readers are referred to read the experiment section in the manuscript for a better understanding of the in-loop and out-of-loop circulations. 

However, in practice, coupling of the environmental noises to the sensing fiber induces local microscopic length changes to $L_\circ$. Considering a sinusoidal disturbance of strength $S_\circ$ with frequency $f_S$ and at an arbitrary phase $\phi_S$, originating at an unknown location, then upon propagating, it is impinging on the fiber with a coupling constant $\kappa$, resulting in its length change,
\begin{align}
    \Delta L_S(t) &= \Delta L_\circ\sin{(2\pi f_S t + \phi_S)} \notag\\
                  &= \kappa S_\circ\sin{(2\pi f_S t + \phi_S)},
\end{align}
where $\Delta L_\circ$ is the maximum length change of the fiber due to the peak local displacement caused by the disturbance. The total length change in $L_\circ$ is the accumulation of effects from all acoustic sources $f_{S, i}$, where $i$ depicts the $i^{\rm{th}}$ source, and is represented as,
\begin{align}
    L(t) &= L_\circ + \sum_i{\Delta L_{S,i}(t)}\notag\\
         &= L_\circ + \sum_i{\Delta L_{\circ,i}\sin{(2\pi f_{S,i}t + \phi_{S,i})}}.
\end{align}
Therefore, the accumulation of phase upon propagation of the probe laser through the perturbed fiber is,
\begin{equation}
    \Phi(t) = \frac{2\pi n_{\rm{eff}} L(t)}{\lambda_L},
\end{equation}
where $\lambda_L$ is the wavelength of the probe laser in vacuum, and $n_{\rm{eff}}$ is the group refractive index of the fibre core. This resultant phase change $\Phi(t)$ in the probe laser carries relevant information about the perturbation and is therefore used as the basis for the sensing. We use self-heterodyne, where an unperturbed local copy of the nearly monochromatic, ultra-low-drift probe laser, $E_L^R(t) = E_\circ^Re^{\Phi_L(t)}$, is being interfered with its counterpart that has traveled through the sensing fiber $E_L^P(t) = E_\circ^Pe^{\Phi_P(t)}$  impinging on a fast photodiode, and the resultant photocurrent is,
\begin{equation}
I(t)\propto 2E^R_\circ E^P_\circ\cos\!\big(\Phi(t)\big),
\end{equation}
where $E^R_\circ$ and $E^P_\circ$ represent amplitudes of the reference and probe, respectively, and
\begin{align}
    \Phi(t)&=\Phi_P(t)-\Phi_L(t)\notag\\
    &= \frac{2\pi n_{\mathrm{eff}}}{\lambda_L}\bigg[L_\circ+\sum_i \Delta L_{\circ,i}\sin(2\pi f_{S,i} t + \phi_{S,i})\bigg]
\label{eq:phase-length}
\end{align}
Therefore, the resulting frequency excursion is,
\begin{equation}
    \chi(t) = \frac{1}{2\pi}\frac{d\Phi(t)}{dt}
\end{equation}
and using $\Phi(t)$ from Eq.~\ref{eq:phase-length}, it further reduces to,
\begin{align}
\chi(t)&= \sum_i
   \Big(\frac{2\pi n_{\mathrm{eff}}f_{S,i}\Delta L_{\circ,i}}{\lambda_L}\Big)
   \cos\!\big(2\pi f_{S,i} t + \phi_{S,i}\big)\notag\\
&= \sum_i \chi_{\circ,i}\,
   \cos\!\Big(2\pi f_{S,i} t + \phi_{S,i}\Big)
\label{eq:excursion_length_relation}
\end{align}
where,
\begin{equation}
    \chi_{\circ,i}=\frac{2\pi n_{\mathrm{eff}}f_{S,i}\Delta L_{\circ,i}}{\lambda_L},
    \label{eq:excursion_displacement}
\end{equation} 
is the excursion from $f_{S,i}$ of the external noise. In a practical scenario, fibers always experience the external perturbations; therefore, upon circulation of the probe laser through the in-loop and out-of-loop as given in Eq.~\ref{eq:ideal_80mhz} and~\ref{eq:ideal_40mhz}, respectively, are modified by the excursion (Eq.~\ref{eq:excursion_length_relation}) resulting from the perturbed fibers. In case of in-loop circulation, the perturbation imprinted on the probe laser consists of two paths, $P_i\to R$ and $P_i \to L \to R$ (Figure~\ref{fig:setup-model}(b) in the manuscript), where $P_i$ denotes the position where the acoustic source with $f_{S, i}$ impinges on the sensing fiber. Therefore, in this in-loop detection channel, the probe laser experiences twice the excursions from $f_{S, i}$, and the laser frequency reaching PD 1 is,
\begin{align}
    \nu_L^{\rm{in}}(t) &= \nu_L^\mathrm{in}+\sum_i\chi_{i,{P_i \to R}}(t)+\sum_i\chi_{i,{P_i\to L \to R}}(t)\notag\\
    &\quad+\Delta\nu_\mathrm{PCF}(2\cdot\tau_\mathrm{PCF}),
    \label{eq:SL_80}
\end{align}
whereas for the out-of-loop $P_i\to L$ circulation, the probe laser experience once the excursion from $f_{S,i}$ and the laser frequency reaching PD 2 is,
\begin{equation}
    \nu_L^{\rm{out}}(t) = \nu_L^\mathrm{out}+\sum_i\chi_{i,{P_i \to L}}(t)+\Delta\nu_\mathrm{PCF}(\tau_\mathrm{PCF}).
    \label{eq:SL_40}
\end{equation}
Here, the additional broadening-cum-drift of the probe laser upon traveling through the PCF at a time $\tau_\mathrm{PCF}$ is given as, 
\begin{equation}
    \Delta\nu_\mathrm{PCF}(\tau_\mathrm{PCF}) = \Delta\nu_L\cdot a(\tau_\mathrm{PCF}) + \frac{d\nu_L}{dt}\cdot\tau_\mathrm{PCF},
    \label{eq:PCF_broadening}
\end{equation}
where $a$ is the broadening factor to $\nu_L$ resultant from a non-ideal PCF that also depends on the length of the PCF. Here, $\Delta\nu_\mathrm{PCF}(2\cdot\tau_\mathrm{PCF})=2\cdot\Delta\nu_\mathrm{PCF}(\tau_\mathrm{PCF})$, since PCF is very stable over timescale $\gg \tau_\mathrm{PCF}$, therefore the resultant to-and-fro broadening of the probe laser is twice that of traveling along one direction. Additionally, when using a nearly monochromatic, ultra-low-drift as the probe laser, the resulting drift $\frac{d\nu_L}{dt}\cdot\tau_\mathrm{PCF}$ is low. In a self-heterodyne technique, the in-loop beat frequency detected at PD 1 is,
\begin{align}
    \delta\nu_\mathrm{in}(t) &= \nu_L-\nu_L^\mathrm{in}(t) \notag \\
                                         &= 80\;\mathrm{MHz}-\Big[\sum_i\chi_{i,{P_i \to R}}(t)+\sum_i\chi_{i,{P_i\to L\to R}}(t)\Big]\notag\\
                                         &\quad-2\cdot\Delta\nu_L\cdot a(\tau_\mathrm{PCF}),
    \label{eq:beat_80}
\end{align}
and at out-of-loop at PD 2 is,
\begin{align}
    \delta\nu_\mathrm{out}(t) &= \nu_L-\nu_L^\mathrm{out}(t)\notag \\
                      &=  40\;\mathrm{MHz}-\sum_i\chi_{i,{P_i \to L}}(t)-\Delta\nu_L\cdot a(\tau_\mathrm{PCF}),
    \label{eq:beat_40}
\end{align}
upon replacing $\nu_L^\mathrm{in}(t)$ and $\nu_L^\mathrm{out}(t)$ as given in the Eq.~\ref{eq:SL_80} and~\ref{eq:SL_40}, respectively. In case of using a low linearly drifting laser, as the probe in the ulDAS, $\frac{d\nu_L}{dt}\cdot\tau_\mathrm{PCF}$ appears as a dc offset in both the reference and in/ out-of-loop circulating lasers in the self-heterodyne detection; therefore, it cancels. However, this cannot be neglected in any standard laser system. Whereas the use of a PCF link ensures $\Delta\nu_L\cdot a(\tau_\mathrm{PCF})<  \sum_i\chi_{i,{P_i \to L}}(t)$ for a nearly monochromatic, ultralow-drift continuous-wave (CW) probe laser, therefore, can be neglected for simplicity.  

In a self-heterodyne, the nearly monochromatic laser plays an important role due to its large coherence length $L_C$ resulting from a sub-Hz linewidth, whereas the low phase noise laser attributes common mode rejection of the laser's intrinsic noise between the short (reference) and delayed (sensing) paths. The RF beat signals, $f_\mathrm{RF}$ are filtered using proper band-pass filters and sent to a precision frequency counter, which produces two time series signals, which are recorded for further processing and data analysis. For the in-loop channel upon removing the $80\,\mathrm{MHz}$ offset we get,
\begin{equation}
\chi_{\rm{in}}(t)
  =\sum_i \chi_{i,\,P_i \to R}(t) + \sum_i \chi_{i,\,P_i\to L \to R}(t),
\end{equation}
and then using Eq.~\ref{eq:excursion_length_relation} it further reduces to,
\begin{align}
  \chi_{\mathrm{in}}(t)&= \sum_i \chi_{\circ,i}
      \cos\bigl(2\pi f_{S,i}(t - t_{R,i}) + \phi_{S,i}\bigr) \notag\\
  &\quad + \sum_i \chi_{\circ,i}
      \cos\bigl(2\pi f_{S,i}(t - 2t_{L,i} - t_{R,i}) + \phi_{S,i}\bigr)\notag \\
  &= 2\sum_i \chi_{\circ,i}
        \cos\bigl(2\pi f_{S,i}(t - t_{R,i}) - 2\pi f_{S,i}t_{L,i} + \phi_{S,i}\bigr)\notag\\
        &\quad\quad\quad\quad \times \cos\bigl(2\pi f_{S,i} t_{L,i}\bigr),
      \label{eq:excursion_80_t}
\end{align}
Similarly for the out-of-loop channel upon removing $40\;\rm{MHz}$ offset we get,
\begin{align}
\chi_{\rm{out}}(t)
  &= \sum_i \chi_{i,\,P_i \to L}(t)\notag\\
  &= \sum_i \chi_{\circ,i}\cos\bigl(2\pi f_{S,i}(t -t_{L,i}) + \phi_{S,i}\bigr).
  \label{eq:excursion_40_t}
\end{align}
Here, $t_{L,i}$ and $t_{R,i}$ represent the travel time of photons from $P_i$ to the lab and to the remote, respectively. Figure~\ref{fig:preliminary}(a) in the manuscript shows recorded $\chi_{\rm{in}}(t)$ and $\chi_{\rm{out}}(t)$, as an example. Both the RF beats $\delta\nu_{in}(t)$ and $\delta\nu_{out}(t)$ are measured by a reciprocal, interpolating counter (k+k), disciplined by an external $10~\rm{MHz}$ reference from a rubidium (Rb) frequency standard, therefore the Alan deviation of the k+k counter nearly follows the Rb standard ($\simeq10^{-11}$ at 1\,s). The counter reports the finite-gate time average of $\delta\nu_{in}(t)$ and $\delta\nu_{out}(t)$ over preset integration time $T$ as,
\begin{align}
F_{\mathrm{meas}}(t_k)&=\frac{1}{T}\int_{t_k}^{t_k+T} f_{\mathrm{RF}}(t)dt \notag\\
                      &=f_{\mathrm{nom}}+\frac{1}{T}\int_{t_k}^{t_k+T}\delta f_{\mathrm{RF}}(t)dt,
\label{eq:gate}
\end{align}
where $t_k$ is the start time and $f_{\rm{nom}}\!\in\!\{40,80\}~\rm{MHz}$. Throughout the measurements $T=1\,\rm{ms}$, which is the minimum allowance by the counter. In the time domain, this is equivalent to rectangular averaging with a measurement filter
\begin{equation}
H(f)=\mathrm{sinc}(\pi f T)e^{-i\pi f T},
\end{equation}
therefore,
\begin{equation}
    |H(f)|^2=\mathrm{sinc}^2(\pi f T),
\end{equation}
which roll off above $\sim 1/T$. The integration time $T=1~\mathrm{ms}$ and its acquisitions via the ADC limit the highest detectable acoustic frequency to 500 Hz (the Nyquist frequency), which can be widened with a better counter and a higher ADC rate. For $1\;\rm{ms}$ integration time the fractional frequency uncertainty is $\sim 10^{-8}$, which is negligible compared to ulDAS resolution of detecting $\delta\nu_{in}$ and $\delta\nu_{out}$. 
\section{Data Processing}
Fast Fourier Transform (FFT)~\cite{Cooley1965AnSeries} of the acquired $\chi_{\rm{in}}(t)$ and $\chi_{\rm{out}}(t)$ as represented by Eq.~\ref{eq:excursion_80_t} and~\ref{eq:excursion_40_t} generates the corresponding $f_{S,i}$ following,
\begin{equation}
    X(f_{S}) = \int_{-\infty}^{\infty} x(t) e^{-j 2\pi f_S t} dt,
    \label{eq:fft_freq}
\end{equation}
where $x(t)$ represents, the excursion for each $f_{S,i}$. The Discrete Fourier Transform (DFT) is commonly computed using the FFT algorithm, which efficiently computes the transformation with a complexity of $ O(N \log N) $. Inverse Fourier Transform (IFT) given as,
\begin{equation}
    x'(t) = \int_{-\infty}^{\infty} X(f_S) e^{j 2\pi f_St} df,
\end{equation}
is used to reconstruct a time-domain signal from its frequency-domain representation as given in Eq.~\ref{eq:fft_freq}, where $x'(t)$ represents $\chi_i(t)$ $=\chi_{0,i}\sin(2\pi f_{S,i}-\phi_{S,i})$ as given in Eq.~\ref{eq:excursion_length_relation}. The Hilbert Transform is used to obtain the analytic signal that carries the information about its instantaneous amplitude and phase, which is given as,
\begin{equation}
    \mathcal{H}\{x'(t)\} = \frac{1}{\pi} \int_{-\infty}^{\infty} \frac{x'(\tau)}{t-\tau} d\tau.
\end{equation}
Here, $x'(t)\equiv \chi_i(t)$ comes from the measurement and $\tau$ represents the sampling time. Therefore the complete wave information of the acoustic signal $S(f_{S,i},t)=\kappa\chi_i(t)$, for $\kappa$ being the coupling constant, is given as,
\begin{equation}
    \mathcal{Z}(t) = \mathcal{H}\{\chi_i (t)\},
\end{equation}
which is useful in demodulation and phase analysis~\cite{Bracewell2000TheApplications}. Upon extraction of the phase of the acoustic signal, i.e. $\it{angle}\left(\mathcal{Z}(t) \right)$, its unwrapping is used to reconstruct the true phase when it is wrapped within a principal interval, such as $-\pi$ to $\pi$. By resolving phase ambiguities, unwrapping allows for extracting meaningful physical information from wrapped phase data which is particularly important in interferometry and spectral analysis \cite{Ghiglia1998Two-dimensionalSoftware}. Standard phase-sensitive distributed acoustic sensors measure the Rayleigh backscatter phase modulo $2\pi$. Therefore, when the true optical phase change exceeds $\pm\phi$, the measured phase wraps, leading to ambiguity that must be unwrapped or corrected; this is a well-recognized limitation in other DAS and can distort or clip strain/acoustic signals, especially under large perturbations or strong environmental noise, because phase unwrapping fails when phase jumps occur between samples~\cite{Li2023PhaseInterference}. In contrast, the ulDAS detects the beat frequencies proportional to the instantaneous optical frequency shift rather than measuring the optical phase modulo $2\pi$; which can be counted or tracked continuously without any modulo ambiguity, so the time derivative of phase (i.e., frequency) yields an unambiguous measure of perturbation-induced optical path length change. As a result, ulDAS inherently avoids the $2\pi$ phase wrapping problem because they measure frequency, i.e., the phase change rate, directly rather than wrapped phase, enabling large dynamic range detection provided the reference and counters are stable. Gaussian filtering is used as a smoothing technique~\cite{Gonzalez2018DigitalProcessing}, which in one dimension is given by:
\begin{equation}
    X(f_S) = \frac{1}{\sqrt{2\pi \sigma^2}} e^{-\frac{f_S^2}{2\sigma^2}},
\end{equation}
where $\sigma$ is the standard deviation.

\begin{figure}[h]
    \begin{center}
        \begin{tikzpicture}[node distance=1.5cm]
            \node (start) [startstop] {Record beatnotes (40 MHz, 80 MHz)};
            \node (fft) [process, below of=start] {Perform FFT (Frequency Domain Analysis)};
            \node (peaks) [process, below of=fft] {Select peaks above a set threshold};
            \node (filter) [process, below of=peaks] {Apply Gaussian filter around peak};
            \node (ifft) [process, below of=filter] {Perform Inverse FFT (Reconstruct Time Signal)};
            \node (hilbert) [process, below of=ifft] {Hilbert Transform (Instantaneous Phase)};
            \node (phase) [process, below of=hilbert] {Compute Phase Difference $\langle\Delta \phi\rangle$};
            \node (position) [startstop, below of=phase] {Estimate Source Position, $X_m$};
            
            \draw [arrow] (start) -- (fft);
            \draw [arrow] (fft) -- (peaks);
            \draw [arrow] (peaks) -- (filter);
            \draw [arrow] (filter) -- (ifft);
            \draw [arrow] (ifft) -- (hilbert);
            \draw [arrow] (hilbert) -- (phase);
            \draw [arrow] (phase) -- (position);
        \end{tikzpicture}
    \end{center}
    \caption{Flow chart showing the data processing algorithm we used in out setup.}
    \label{fig:algo_flowchart}
\end{figure}
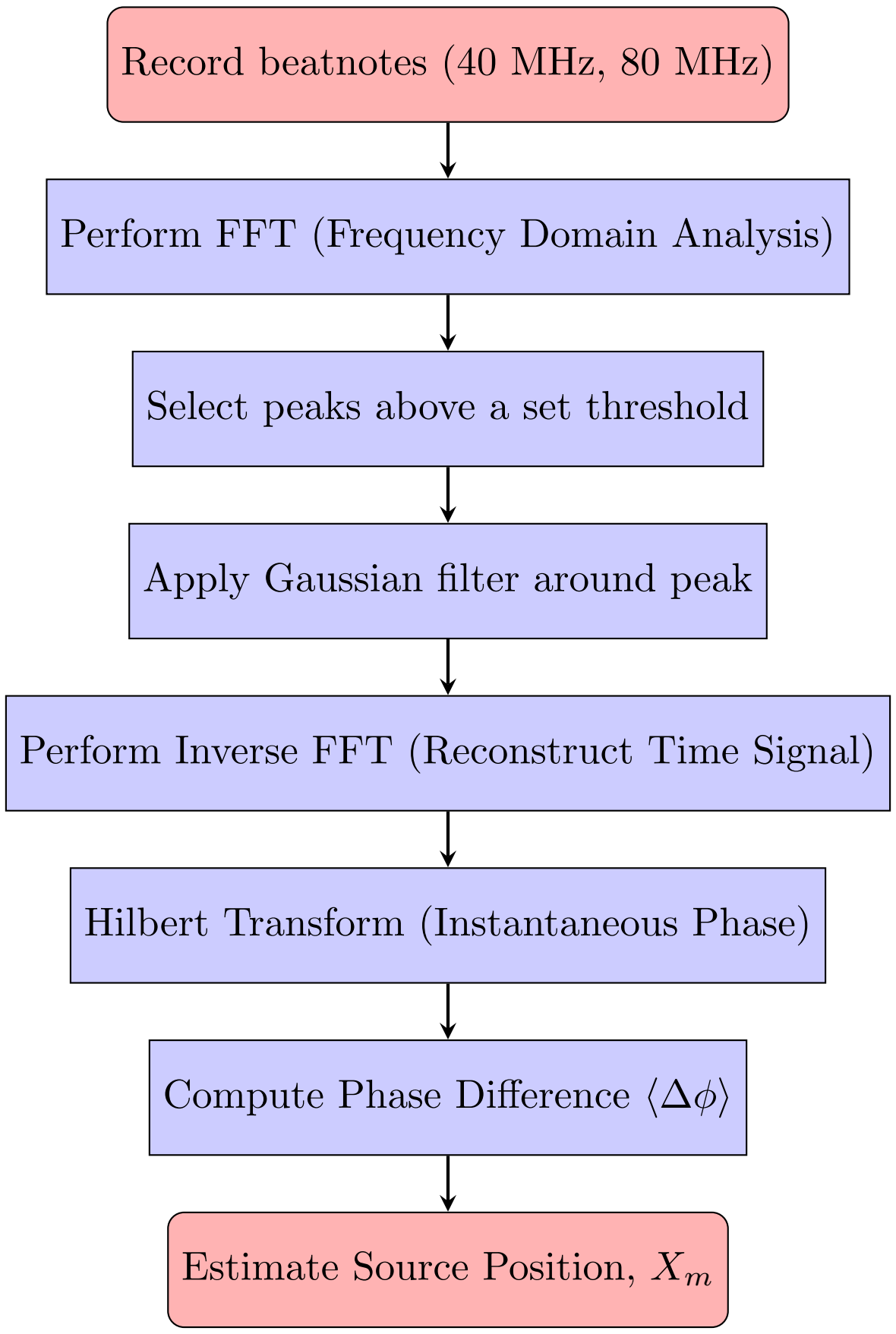

Following the above signal processing techniques, $\chi_{\rm{in}}(t)$ and $\chi_{\rm{out}}(t)$ are processed and the corresponding algorithm flowchart is shown in Figure~\ref{fig:algo_flowchart}.
Data processing beat notes $\delta\nu_{in}(t)$ and $\delta\nu_{out}(t)$ (Eq.~\ref{eq:beat_80} and~\ref{eq:beat_40} at a sampling rate of 1000 Hz (Figure~\ref{fig:preliminary}(a) in the manuscript) followed by FFT (Eq.~\ref{eq:fft_freq}) for both the time series to obtain the frequency domain information (Figure~\ref{fig:preliminary}(b) in the manuscript). We then identify all the peaks above a certain excursion threshold, which is set to a value when number of peaks saturates. Then, we apply a Gaussian filter of required full width at half maximum ($\rm{FWHM}\approx2.355\sigma$) around the identical peaks from the post FFT data of $\delta\nu_{in}(t)$ and $\delta\nu_{out}(t)$. Then, we perform an IFT and get the real part and reconstruct the acoustic source such as excursion and frequency modulation of the disturbance over time. This assumes the acoustic source is sinusoidal in nature, $S(f_{S,i},t)=S_\circ\sin(2\pi f_{S,i}t)$. Finally, a Hilbert transform of the IFT data provides instantaneous phase information, and their difference between the two time varying signals as given in Eq.~\ref{eq:excursion_80_t} and~\ref{eq:excursion_40_t}, i.e. $\phi_{in, i}=[2\pi f_{S,i}(t-t_{R,i})-2\pi f_{S,i}t_{L,i}+\phi_{S,i}]$ and $\phi_{out, i}=[2\pi f_{S,i}(t-t_{L,i})+\phi_{S,i}]$ gives,
\begin{equation}
    \Delta \phi_i = \phi_{out,i} - \phi_{in,i} = 2\pi f_{S,i} t_{R,i}.
\end{equation}    
We take an average value of the phase difference $\bar{\Delta\phi_i}$ over a sample size in $2^n$-scale, where $n$ varies from 10 to 24, and use it to find the geometric mean position of the source interacting with the fibre ($P$) as,
\begin{equation}
    \bar{X}_{m,i} = c_f\cdot t_{R,i} = \frac{c}{n_\mathrm{eff}}\cdot\frac{\bar{\Delta\phi}}{2\pi f_{S,i}},
\end{equation}    
where $c$ is the speed of light in vacuum. For statistical understanding, we repeat the process over several time samples corresponding $n$ = 10 to 24, of equal length to get the mean position $X_m$ and the standard deviation gives the inaccuracy $\Delta X_m$ in determining $X_m$. Also from the frequency spectrum after FFT analysis, we get the excursion $\chi_{\circ,i}$ produced by the $i^{\rm{th}}$ acoustic source at a frequency $f_{S,i}$, and then using Eq.~\ref{eq:excursion_displacement}, we obtain displacement,
\begin{equation}
    \mathcal{D}_i=\frac{\lambda_L}{2\pi n_{\rm{eff}} f_{S,i}} \chi_{\circ,i}.
\end{equation}
In deriving the above, we assume that the source only produces strain along the fibre. Further, following the concepts of simple harmonic motion, the peak-particle velocity (PPV) resulting from $S(f_{S,i},t)$ is:
\begin{align}
    \nu_i &= \frac{\lambda_L}{n_{\rm{eff}}} \chi_{\circ,i},
\end{align}
and the corresponding strain,
\begin{equation}
    \varepsilon_i = \frac{\mathcal{D}_i}{L_{\circ,i}},
\end{equation}
where $L_{\circ,i}$ is the length of the fibre that is affected by  $S(f_{S,i},t)$. For example, the marker frequencies are produced using a $2\,\rm{m}$ fibre wrapped on the speaker, therefore $L_{\circ,i}=2\,\rm{m}$ for them.

All data processing is performed using Python with the help of the following libraries: NumPy~\cite{Harris2020ArrayNumPy}, SciPy~\cite{Virtanen2020SciPyPython}, Pandas~\cite{McKinney2022PythonJupyter}, and Matplotlib~\cite{Hunter2007Matplotlib:Environment}.
\section{Impact of a Super-Coherent Laser}
An Ultra-stable and narrow linewidth, $\Delta\nu<1\,\rm{Hz}$ laser have low intrinsic phase noise and long coherence length $L_C = c/\pi\Delta\nu \simeq 10^8 \rm{m}$ for $\Delta\nu=1\,\rm{Hz}$, which are essential requirements to enhance the sensitivity of the interferometric sensing either homodyne base or heterodyne base detections \cite{Hagemann2014Ultrastable1019/s,Coddington2008CoherentCombs}. Any environmental noises perturbing the phase of such highly coherent photons propagating through the distributed fiber, therefore, adds phase noise, which in the ulDAS scheme is being detected by the heterodyne technique and relevant information is extracted thereafter. The coherence length for a laser having $\Delta\nu=1\,\rm{Hz}$ is significantly longer than the present range of any optical fibre based DAS. This immense coherence length ensures phase correlation between the reference and the probe propagating through a sensing arm in a self-heterodyne scheme, enabling highly sensitive detection of perturbations over a long, distributed fiber. Other than narrow linewidth, low and linear drift of the laser's center frequency $\nu_L$ over time also plays a crucial role. Frequency drift $\Delta\nu_{\rm{drift}}(t)$ of the laser resulting in a phase change over a period $t$ is given by;
\begin{equation}
    \Delta \Phi_{\mathrm{drift}}(t) = 2\pi \int_0^t \Delta \nu_{\mathrm{drift}}(t') dt' = 0.21t\,\mathrm{rad},
\end{equation}
which is specific to the super-coherent laser used in our system, having $\Delta\nu_{\mathrm{drift}}$ $= 33\,\rm{mHz/s}$. For an integration time of 4.5 $\mu$s, which corresponds to the combined propagation delay in the 464 m long sensing fiber and the 464 m long PCF, as used in our experiment, the laser acquires a phase change of only 938 nrad. The interferometric detection is employed in ulDAS where the light, upon transmitting through the sensing fiber, beats against a local reference derived from the same laser; therefore, $\Delta\Phi_{\rm{drift}}(t)$ appears as a DC offset, only when $\Delta\nu_{\mathrm{drift}}(t)$ is linear with time. This renders the ulDAS immune to slow linear frequency drifts, enabling accurate phase demodulation and the detection of acoustic events. Therefore, the combination of a narrow-linewidth, low-linear-drift CW laser not only extends the sensing length but also guarantees the phase stability of the probe laser, which is essential for robust interferometric sensing of acoustic signals. To support the importance of a super-coherent laser in ulDAS, we numerically simulate the mean position $X_m$ on the fibre where an acoustic disturbance $S(S_0,f_S,x_0,y_0,z_0,t)$ interacts with the sensing fibre upon propagating via the elastic medium for varying laser properties e.g. stability and linewidth ($\Delta\nu$) as shown in Figure~\ref{fig:laser-stability}(a) in the manuscript. The obtained results of determining $X_m$ with a certain accuracy $\Delta X_m$ for these laser properties are shown in Figure~\ref{fig:laser-stability}(b), and the same is also compared with the experimental results.
\bibliographystyle{MSP}
\bibliography{references}